\documentclass[showkeys,12pt]{revtex4}
\usepackage[utf8]{inputenc}
\usepackage[T1]{fontenc}
\usepackage{lmodern}
\usepackage{epsfig}
\usepackage{array}
\usepackage{amsmath}
\usepackage{epstopdf}
\usepackage{graphicx}
\graphicspath{/}
\usepackage{siunitx}
\begin{document}

\title{The proton charge root-mean-squared radius $r_p=\sqrt{<r^2_{Ep}>}$ values from the spacelike region proton electric form factor data and from the muon hydrogen atoms experiments.}

\author{Erik Barto\v s}
\affiliation{Institute of Physics, Slovak Academy of Sciences, Dúbravská cesta 9, 845\,11 Bratislava, Slovak Republic}

\author{Stanislav Dubni\v cka}
\affiliation{Institute of Physics, Slovak Academy of Sciences, Dúbravská cesta 9, 845\,11 Bratislava, Slovak Republic}

\author{Anna Zuzana Dubni\v ckov\'a}
\affiliation{FMFI UK, Mlynská dolina F1, 842 48 Bratislava, Slovak Republic}

\author{Andrej Liptaj}
\affiliation{Institute of Physics, Slovak Academy of Sciences, Dúbravská cesta 9, 845\,11 Bratislava, Slovak Republic}

\author{Noel Vincze}
\affiliation{Institute of Physics, Slovak Academy of Sciences, Dúbravská cesta 9, 845\,11 Bratislava, Slovak Republic}

\date{\today}

\begin{abstract}
The proton charge \textit{rms} radius value $r_p=\qty{0.87900\pm0.00781}{fm}$ from the MAMI electron-proton scattering data on $G^p_E(t)$ at the negative values of the momentum transfer squared $\qty{-0.5524}{GeV^2}<t<\qty{-0.0152}{GeV^2}$, obtained by various kinds of flexible models, is in strong disagreement with the most credible value $r_p=\qty{0.84184\pm 0.00067}{fm}$ obtained by a measurement of the muon hydrogen atom Lamb shifts at the Paul Scherrer Institute in Switzerland. This discrepancy has most likely initiated the new electron-proton scattering experiment at the Jefferson Laboratory (PRad), providing data on $G^p_E(t)$ at the negative values of the momentum transfer squared $\qty{-0.058188}{GeV^2}<t<\qty{-0.000215}{GeV^2}$ to be even closer to the definition point $t=0$ of $<r^2_{Ep}>$ than MAMI experiment, from which the proton charge \textit{rms} radius value $r_p=\qty{0.83100\pm0.00439}{fm}$ has been found using a specific rational function, supporting the value from two previous muon hydrogen atom Lamb shifts experiments. As one can not expect a new electron-proton experiment with a high-precision in the near future to remove the above discussed discrepancies, we are investigating here the proton charge \textit{rms} radii values from both MAMI and PRad electron-proton scattering data on $G^p_E(t)$ by means of the most accomplished Unitary and Analytic model of the nucleon electromagnetic structure which does not prescribe a functional form for a description of data beforehand. The model is based on a correct consideration of the analyticity, unitarity, normalization, asymptotic behaviors of $G^p_E(t)$ and depends only on definitely experimentally confirmed vector meson resonances.
\end{abstract}

\maketitle

\section{Introduction}

   The size of the electromagnetic (EM) structure of the proton, to be compound of three (u,u.d)-quarks, is given phenomenologically by the charge root-mean-squared
(rms)-radius $r_p=\sqrt{<r^2_{Ep}>}$ value, defined by the proton electric form factor (FF) $G_{Ep}(t)$ in the spacelike region as follows.

   The charge distribution $\rho(\vec{r})$ in the proton is defined by the Fourier transformation of the proton electric FF in the spacelike region $G_{Ep}(t)$ as a
function of the momentum transfer squared $t=q^2=-Q^2$ in the elastic scattering of electrons on the protons $e^-p \to e^-p$

\begin{eqnarray}
  \rho(\vec{r})=\frac{1}{(2\pi)^3} \int{G_{Ep}(-Q^2)}e^{i\vec{Q}\vec{r}} d^3Q.
\end{eqnarray}

   Then the inverse Fourier transformation is

\begin{eqnarray}\label{IFT}
   G_{Ep}(-Q^2)=\int \rho(\vec r) e^{-i \vec{Q} \vec{r}} d^3r.
\end{eqnarray}

   If $\rho(\vec r)$ in (\ref{IFT}) is taken to be a spherically symmetric distribution, then the previous relation can be rewritten into the spherical coordinates and
the integration over $\theta$ and $\phi$ angles gives

\begin{eqnarray}
   G_{Ep}(-Q^2)=4\pi \int_0 ^{\infty} \frac{\sin Qr}{Qr} \rho(r) r^2 dr.
\end{eqnarray}

   For the case of $Qr<<1$

\begin{eqnarray}
    \sin Qr \approx Qr-\frac{(Qr)^3}{6}+...
\end{eqnarray}
and

\begin{eqnarray}\label{decompFF}
   G_{Ep}(-Q^2)=4\pi \int_0 ^{\infty} \rho(r)r^2dr - \frac{4\pi Q^2}{6} \int_0 ^{\infty} \rho(r)r^4dr + ...
\end{eqnarray}

   If further the charge distribution density normalization

\begin{eqnarray}
   \int_0 ^{\infty} \rho(r)4 \pi r^2dr = 1
\end{eqnarray}
and the definition of the charge-mean-square radius

\begin{eqnarray}
  <r^2_{Ep}>=\int_0 ^{\infty} \rho(r)r^2 4 \pi r^2dr
\end{eqnarray}
are taken into account, then one obtains from (\ref{decompFF})

\begin{eqnarray}
   G_{Ep}(t)=1+\frac{t}{6}<r^2_{Ep}>.
\end{eqnarray}

From the latter

\begin{eqnarray}
 6\: lim_{\mid{t\rightarrow 0}}\frac{G_{Ep}(t)-G_{Ep}(0)}{t-0}=<r^2_{Ep}>
\end{eqnarray}

and

\begin{eqnarray}\label{rms}
   <r^2_{Ep}>={6\frac{dG_{Ep}(t)}{dt}}\vert_{t=0}.
\end{eqnarray}
In the same way the charge root-mean-squared (rms)-radius
\begin{eqnarray}
   r_p=\sqrt{<r^2_{Ep}>}
\end{eqnarray}
is deduced from the latter.

\section{Methods of experimental determination of $<r^2_{Ep}>$}

   Two basically different kinds of the experimental determination of $r_p=\sqrt{<r^2_{Ep}>}$ are known. The Lamb shift measurements performed on the hydrogen type
atoms and measurements of the proton electric FF $G_{Ep}(t)$ data in the spacelike and timelike regions.

   The most current data on $|G_{Ep}(t)|$ in the timelike region do not reproduce the data on the total cross section $\sigma(e^+e^- \to p \bar p)$ well \cite{DD1},
from which originally they have been extracted. Moreover, they always lie above the threshold $s=4M^2_p$ and one needs an analytic continuation of the fitted function to the point t=0 for a determination of $<r^2_{Ep}>$. Therefore we do not consider them in our further investigations.

   The spacelike region data, obtained by the precise electron-proton elastic scattering measurements of the differential cross sections very close to $t=0$ point are
more reliable, because $<r^2_{Ep}>$ is given just by the slope of $G_{Ep}(t)$ at t=0 (\ref{rms}).

   The spectroscopy of hydrogen atoms, either of the electron type $e H$ or the muon type $\mu H$, is the second traditional method for determination of the proton
charge radius. Nonetheless the Lamb shift measurements performed on the muon hydrogen type atoms $\mu H$ are more reliable determinations of $r_p=\sqrt{<r^2_{Ep}>}$ in comparison with the electron hydrogen type atom $e H$, as the muon is about 200 times heavier than the electron, so the atomic Bohr radius is correspondingly about 200 times smaller in $\mu p$ in comparison with $e p$ hydrogen atom. Thus effects of the finite size of the proton on the muon hydrogen atom spectroscopy are enhanced in comparison with the electron hydrogen atom, and therefore the most credible value of the proton charge radius up to now is $r_p=\sqrt{<r^2_{Ep}>}=0.84184 \pm 0.00067$ from the spectroscopy of muon hydrogen atom \cite{Pohl},\cite{Antognini}.

   There are now two relevant recent measurements of the $G_{Ep}(t)$ in the spacelike region \cite{Bernauer} and \cite{Xiong}.

   In both cases, measurements of the unpolarized elastic scattering $e^- p \to e^- p$ differential cross sections for a fixed momentum transfer squared
"t"  is carried out, with subsequent extraction of the data on $G_{Ep}(t)$ by the Rosenbluth straight-line plot technique \cite{Rosenbluth}, in which however an accuracy of obtained $G_{Ep}(t)$ data is decreasing with increased negative values of "t", therefore measurements are carried out at lowest possible negative values of "t" as
is possible.

   The differential cross section of the $e^- p \to e^- p$ process in the one-photon-exchange approximation and in the Laboratory system with the electron beam
energy $E_1$ and $\theta$ electron scattering angle, takes the form

\begin{equation}\label{difcssl}
 \frac{d\sigma^{lab}(e^- p \to e^- p)}{d\Omega}=\frac{d\sigma}{d\Omega}_{Mott}[A(t) +B(t)\tan^2\theta/2]
\end{equation}
where
\begin{eqnarray}
  A(t)&=&\frac{G^2_{Ep}-t/{4m^2_p}G^2_{Mp}}{1-t/{4m^2_p}}\\
  B(t)&=&-2t/{4m^2_pG^2_{Mp}},
\end{eqnarray}
and
\begin{equation}
 \frac{d\sigma}{d\Omega}_{Mott}=\frac{\alpha^2}{4E_1^2}\frac{\cos^2(\theta/2)}{\sin^4(\theta/2)}
 \frac{1}{1+(\frac{2E_1}{m_p})\sin^2(\theta/2)}
\end{equation}
is the Mott's cross section of the scattering of relativistic electrons on pointlike and spinless charged particle.

   Then the ratio $\frac{d\sigma^{lab}(e^- p \to e^- p)}{d\Omega}/\frac{d\sigma}{d\Omega}_{Mott}$, when evaluated for the electron energy $E_1$ for a fixed momentum
transfer squared "t"
\begin{equation}\label{momtrsqrt}
    t=-\frac{4E_1^2 \sin^2 \theta/2}{1+2E_1/m_p \sin^2 \theta/2}
\end{equation}
yields a straight line when plotted against $\tan^2\theta/2$ (see (\ref{difcssl})), with the slope $B(t)$ and intercept $A(t)$. The latter give information on the proton electric $G_{Ep}(t)$ and proton magnetic $G_{Mp}(t)$ FFs data, separately.

   Nevertheless, by means of such Rosenbluth straight-line plot technique \cite{Rosenbluth}, as we have mentioned above, an information on the proton EM FFs in the
spacelike region as a function of the momentum transfer squared "t" is credible only for small values of the negative "t". It follows from intercept $A(t)$ that with increased negative values of "t", the contribution of the electric $G^p_E(t)$ FF is remarkably suppressed in comparison with $G^p_M(t)$ FF. As a result there is such critical value of "t" behind which the obtained error of $G^p_E(t)$ exceeds its value.

   Consequently, in Mainz \cite{Bernauer}, with the aim to obtain a credible proton charge  \textit{rms} radius, measurements at very small negative values of
"t", -0.5524GeV$^2$< t < -0.0152GeV$^2$, have been carried out and 77 experimental points on $G^p_E(t)$ and 77 on $G^p_M(t)$ with errors have been measured. From such MAMI data on $G^p_E(t)$ by various kinds of flexible models the following value of the proton charge \textit{rms} radius with error has been extracted
\begin{eqnarray}\label{MAMIRAD}
  r_p=0.87900 \pm 0.00781 fm,
\end{eqnarray}
to be in a disagreement with the credible value
\begin{eqnarray}\label{mhaRAD}
  r_p=0.84184 \pm 0.00067 fm,
\end{eqnarray}
obtained by a measurement of the muon hydrogen atom Lamb shift at the Paul Scherrer Institute (PSI) in Switzerland \cite{Pohl},\cite{Antognini}, which is considered to be one of the fundamental experiments in atomic spectroscopy for more than 40 years.

   This disagreement probably provoked another measurements at Jefferson Lab at even smaller negative values of "t", -0.058188 GeV$^2$<t<-0.000215 GeV$^2$, providing 71
experimental points on $G^p_E(t)$ \cite{Xiong}, from which by means of the prescribed rational function the proton charge \textit{rms} radius value with error has been determined
\begin{eqnarray}\label{PRad}
  r_p=0.83100 \pm 0.00439 fm,
\end{eqnarray}
supporting the value from the measurement of the muon hydrogen atom Lamb shift.

    With the hope to clarify the latter situation, further we investigate both experimental data \cite{Bernauer} and \cite{Xiong} by means of the same accomplished
Unitary and Analytic (U$\&$A) model of nucleon EM structure, which unequivocally prescribes a functional form of $G^p_E(t)$ FF and is constructed as follows.

   The model takes into account explicitly the analyticity, unitarity condition, normalization, asymptotic behavior of the proton EM FFs and depends only on definitively
experimentally confirmed \cite{PDG} vector meson resonances $\omega(782),\phi(1020),\omega'(1420),\omega''(1650),\phi'(1680),\phi''(2170)$, $\rho(770),\rho'(1450),\rho''(1700)$.

   Practically it is applied to the Dirac and Pauli isoscalar and isovector FFs, $F_{1s}, F_{1v}, F_{2s}, F_{2v}$, which are related to the proton EM FFs by the
relations

\begin{eqnarray}\label{relEMFFs}
G^p_E(s)=[F_{1s}(s)+F_{1v}(s)]+\frac{s}{4m^2_p}[F_{2s}(s)+F_{2v}(s)]\\
G^p_M(s)=[F_{1s}(s)+F_{1v}(s)]+[F_{2s}(s)+F_{2v}(s)]
\end{eqnarray}
with the norm
\begin{eqnarray}
G^p_E(0)=1; G^p_M(0)=\mu_p
\end{eqnarray}
and
\begin{eqnarray}\label{normffs}
F_{1s}(0)=F_{1v}(0)=\frac{1}{2}; F_{2s}(0)=\frac{1}{2}(\mu_p+\mu_n-1); F_{2v}(0)=\frac{1}{2}(\mu_p-\mu_n-1),
\end{eqnarray}
where $\mu_p=2.79284\mu_N$ and $\mu_n=-1.91304\mu_N$ are the magnetic moments of the proton and neutron, respectively, expressed in the nuclear magneton units $\mu_N$.

   A construction of any form of the hadron U$\&$A model, including also the most accomplished U$\&$A model of the proton EM structure, is always starting from the
zero-width vector-meson-dominance (VMD) model,

\begin{eqnarray}\label{VMD}
   F_{s,v}(s)=\sum^n_{i=1}\frac{m^2_i}{m^2_i-s}(f_{ihh}/f_i),
\end{eqnarray}

first by the incorporation of the correct asymptotic behavior, generally to be $1/s^m, 1<m\leq n$, where "n" is the number of considered resonances.

   With this goal, the results of the papers \cite{wpch1} and \cite{wpch2} are utilized, where first (\ref{VMD}) is transformed into a rational function with a common
denominator and the polynomial of degree (n-1) in the numerator. Then requiring the first (m-1) coefficients from the highest power "s" in the numerator to be zero, a complicated system of linear homogeneous algebraic equations for coupling constant ratios $a_i=(f_{ihh}/f_i)$ is found \cite{wpch1}.

   However, utilizing the (m-1) superconvergent sum rules for the imaginary part of FFs, applying the assumed analytic properties of FFs \cite{wpch1} and approximating
$Im F(s)$ by the $\delta$-function, a more simple system of (m-1) algebraic equations is derived, which are proved \cite{wpch1} to be equivalent to the previous one.
Finally a general solution of the simpler system of (m-1) algebraic equations  \cite{wpch2}, respecting normalization conditions (\ref{normffs}), for the isoscalar and isovector parts of FFs in the form of VMD model, is found. For n>m one has

\begin{eqnarray}\label{GF1}
   F_{v,s}(s)=F_{v,s}(0) \frac{\prod^m_{j=1} m^2_j}{\prod^m_{j=1}(m^2_j-s)}+\sum^n_{k=m+1}\{\sum^m_{i=1}\frac{m^2_k}{(m^2_k-s)}.\\\nonumber
   .\frac{\prod^m_{j\neq k,j=1}m^2_j}{\prod^m_{j\neq k,j=1}(m^2_j-s)}\frac{\prod^m_{j\neq i,j=1}(m^2_j-m^2_k)}{\prod^m_{j\neq i,j=1}(m^2_j-m^2_i)}-\\
   -\frac{\prod^m_{j=1}m^2_j}{\prod^m_{j=1}(m^2_j-s)}\}(f_{kNN}/f_k)\nonumber
\end{eqnarray}

and for n=m the relation

\begin{eqnarray}\label{GF2}
   F_{v,s}(s)=F_{v,s}(0) \frac{\prod^n_{j=1} m^2_j}{\prod^n_{j=1}(m^2_j-s)},
\end{eqnarray}

is found.

   In VMD models for $F_{1s}(s), F_{1v}(s), F_{2s}(s), F_{2v}(s)$ the normalization conditions (\ref{normffs}) have been required, leading to a considerable reduction of
number of free parameters of the constructed U$\&$A model.

\begin{figure}
    \includegraphics[width=0.25\textwidth]{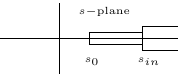}\hspace{0.3cm}
    \includegraphics[width=0.25\textwidth]{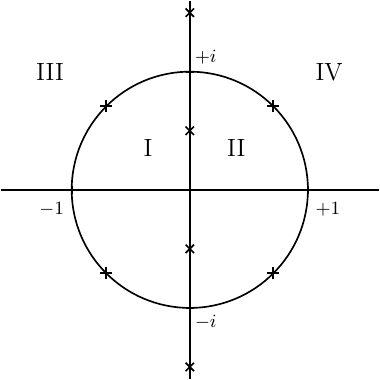}\\
\caption{Complex s-plane with square root branch points $s_0$ and $s_{in}$ (left) and conformally mapped four sheeted Riemann surface into one plane with unit disc (right).}\label{FIG.1}
\end{figure}

   Subsequently the analytic properties of the electric $G^p_E(t)$ and magnetic $G^p_M(t)$ proton FFs in the timelike region \cite{DD2}, \cite{AZDD} are built in,
as presented in Fig.1: Two square-root branch points in $F_{1s}(s), F_{1v}(s), F_{2s}(s), F_{2v}(s)$ are introduced by the lowest possible $s_0$ and the effective inelastic $s_{in}$ threshold, both on the positive real axis (see Fig.1 left) by means of the inverse transformation
\begin{eqnarray}
   s=s_0-\frac{4(s_{in} - s_0)}{[1/V-V]^2}
\end{eqnarray}
of the function
\begin{eqnarray}\label{confmap}
 V(s)=i\frac{\sqrt{(\frac{s_{inl}-s_0}{s_0})^{1/2}+(\frac{s-s_0}{s_0})^{1/2}}-
   \sqrt{(\frac{s_{inl}-s_0}{s_0})^{1/2}-(\frac{s-s_0}{s_0})^{1/2}}}
   {\sqrt{(\frac{s_{inl}-s_0}{s_0})^{1/2}+(\frac{s-s_0}{s_0})^{1/2}}+
   \sqrt{(\frac{s_{inl}-s_0}{s_0})^{1/2}-(\frac{s-s_0}{s_0})^{1/2}}},
\end{eqnarray}
to the VMD terms in (\ref{GF1}) and (\ref{GF2}). As a result any VMD term in (\ref{GF1}) and (\ref{GF2}) so far in the zero-width approximation is transformed into the factorized form

\begin{eqnarray}\label{fctfrm}
  \big(\frac{1-V^2}{1-V_N^2}\big)^2\frac{(V_N-V_{r0})(V_N+V_{r0})(V_N-1/V_{r0})(V_N+1/V_{r0})}{(V-V_{r0})(V+V_{r0})(V-1/V_{r0})(V+1/V_{r0})}
\end{eqnarray}
where the asymptotic behavior of (\ref{GF1}) and (\ref{GF2}) as $s \to \pm \infty$  is now completely determined by the product of the first, so-called the asymptotic terms in (\ref{fctfrm}), as the second terms for $s \to \pm \infty$ turns out to be a final real constant. In the relation (\ref{fctfrm}) the $V_N=V(0)$ and $V_{r0}$ are the normalization points in the V-plane and the position of the considered resonance in the zero-width approximation, respectively.

   Finally, the instability of vector mesons by the Breit-Wigner form $m^2_r \to ({m_r-i\Gamma/2})^2$ is introduced.

  The mapping (\ref{confmap}) transforms the corresponding four-sheeted Riemann surface (see FIG.1 left), on which nucleon EM FFs
$F_{1s}(s),F_{1v}(s),F_{2s}(s),F_{2v}(s)$ are defined, into one plane (see FIG.1 right) with unit disc, whereby the first physical sheet of the Riemann surface is completely mapped into left half disc, the second sheet is mapped into right half disc, the third sheet into left half plane except the left half disc and finally the fourth sheet is mapped into right half plane except the right half disc.

   Then proton isoscalar and isovector EM FFs $F_{1s}(s), F_{1v}(s), F_{2s}(s), F_{2v}(s)$ are expressed in the form of algebraic functions, as presented in
{\bf Appendix A}, to be defined on the four sheeted Riemann surface with inclusion of contributions of complex conjugate pairs of the vector meson resonance poles, placed exclusively on unphysical sheets, corresponding to the unstable vector mesons experimentally confirmed in PDG \cite{PDG}.

   The four sheets of the Riemann surfaces under consideration are generated by the lowest possible square root branch point ''$s_0$''  and an effective square root
branch point ''$s_{in}$'' ($s_{in}>s_0$), simulating contributions of all important higher inelastic thresholds into proton EM FFs, which is therefore left to be a free parameter of the constructed model.

   First the MAMI data on $G^p_E(t)$ \cite{Bernauer} have been analysed with a such model by the CERN programm MINUIT \cite{JmRoo} and the result is presented in TABLE I
and in Fig. 2.

\begin{table}
\begin{tabular}{cc}
\hline
  $s^{1s}_{in}= (2.1394\pm 0.0020) GeV^2$ & $s^{1v}_{in}= (6.0737\pm 0.0280) GeV^2;$\\
  $s^{2s}_{in}= (2.9152\pm 0.0031) GeV^2$ & $s^{2v}_{in}= (6.9537\pm 0.0206) GeV^2;$\\
  $(f^{(1)}_{\omega' pp}/f_{\omega'})= -3.7049\pm 0.0220$ & $(f^{(1)}_{\phi' pp}/f_{\phi'})= 4.8061\pm 0.0214;$\\
  $(f^{(1)}_{\omega pp}/f_{\omega})= -0.7968\pm 0.0477$ & $(f^{(1)}_{\phi pp}/f_{\phi})= -0.7897\pm 0.2651;$\\
  $(f^{(2)}_{\phi' pp}/f_{\phi'})= -0.3260\pm 0.6000$ & $(f^{(2)}_{\omega pp}/f_{\omega})=1.2083\pm 0.5102;$\\
  $(f^{(2)}_{\phi pp}/f_{\phi})= 0.3214\pm 0.1903$ & $(f^{(1)}_{\rho pp}/f_{\rho})= -0.1326\pm 0.0038;$\\
\hline
\end{tabular}
\caption{The values of parameters obtained by a fit of the MAMI data by the most accomplished U$\&$A model of the proton EM structure in {\bf Appendix A} with $\chi^2/ndf=1.238$.}
\end{table}

\begin{figure}[ht]
\includegraphics[width=80mm]{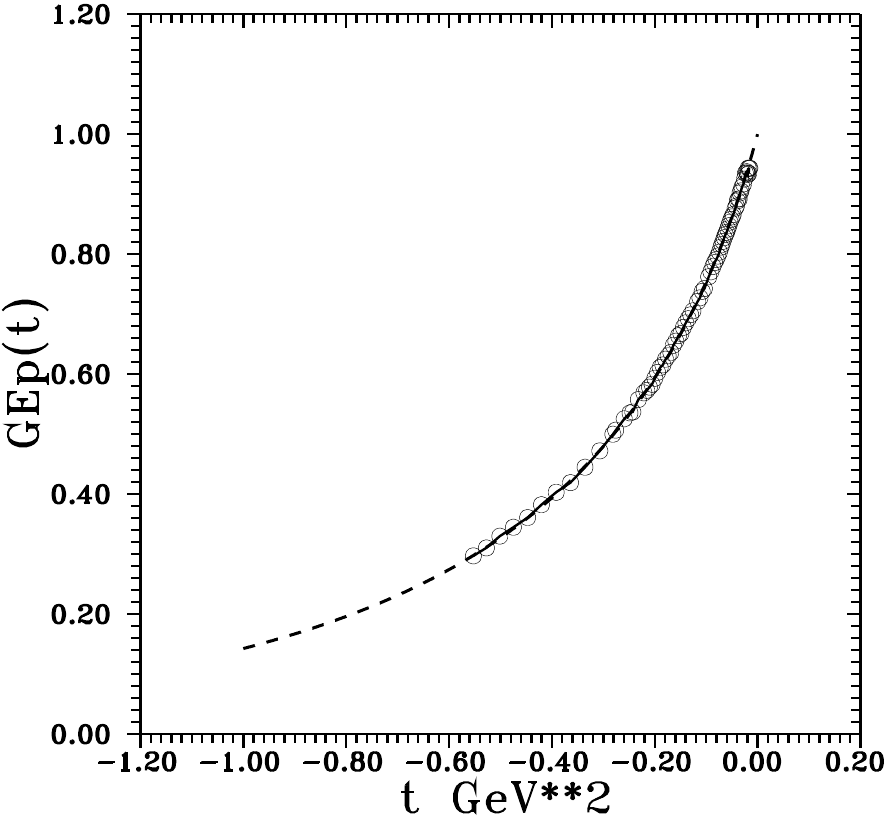}
\caption{A description of the MAMI data on $G^p_E(t)$ by the most accomplished U$\&$A model of the proton EM structure in {\bf Appendix A}.}\label{Fig:2}
\end{figure}

   The parameter values from TABLE I in $G^p_E(t)$ provide the proton charge (\textit{rms}) radius value
\begin{eqnarray}\label{MAMInov}
  r_p=0.8708 \pm 0.0013 fm,
\end{eqnarray}
which is slightly lower than the value $r_p=0.87900\pm0.00781 fm$ evaluated by means of the description of MAMI data with various kinds of flexible models \cite{Bernauer}, however still inconsistent with the credible value from the muon hydrogen atom Lamb shift measurements $r_p=0.84184\pm0.00067 fm$.

   Afterwards the PRad data on $G^p_E(t)$ \cite{Xiong} have been analysed with the same model by the CERN programm MINUIT \cite{JmRoo} and the result is presented in
TABLE II and in Fig. 3.

\begin{table}
\begin{tabular}{cc}
\hline
  $s^{1s}_{in}= (2.1275\pm 0.0191) GeV^2$ & $s^{1v}_{in}= (6.0928\pm 0.1031) GeV^2;$\\
  $s^{2s}_{in}= (3.2094\pm 1.6772) GeV^2$ & $s^{2v}_{in}= (4.3332\pm 1.5273) GeV^2;$\\
  $(f^{(1)}_{\omega' pp}/f_{\omega'})= -3.9175\pm 0.1794$ & $(f^{(1)}_{\phi' pp}/f_{\phi'})= 4.7351\pm 0.1750;$\\
  $(f^{(1)}_{\omega pp}/f_{\omega})= -0.7277\pm 0.2074$ & $(f^{(1)}_{\phi pp}/f_{\phi})= -0.0728\pm 0.0251;$\\
  $(f^{(2)}_{\phi' pp}/f_{\phi'})= 1.8252$ & $(f^{(2)}_{\omega pp}/f_{\omega})=-0.0075;$\\
  $(f^{(2)}_{\phi pp}/f_{\phi})= -0.4988$ & $(f^{(1)}_{\rho pp}/f_{\rho})= -0.1507\pm 0.0418;$\\
\hline
\end{tabular}
\caption{The values of parameters obtained by a fit of the PRad data by the most accomplished U$\&$A model of the proton EM structure in {\bf Appendix A} with $\chi^2/ndf=0.426$.}
\end{table}

\begin{figure}[ht]
\includegraphics[width=80mm]{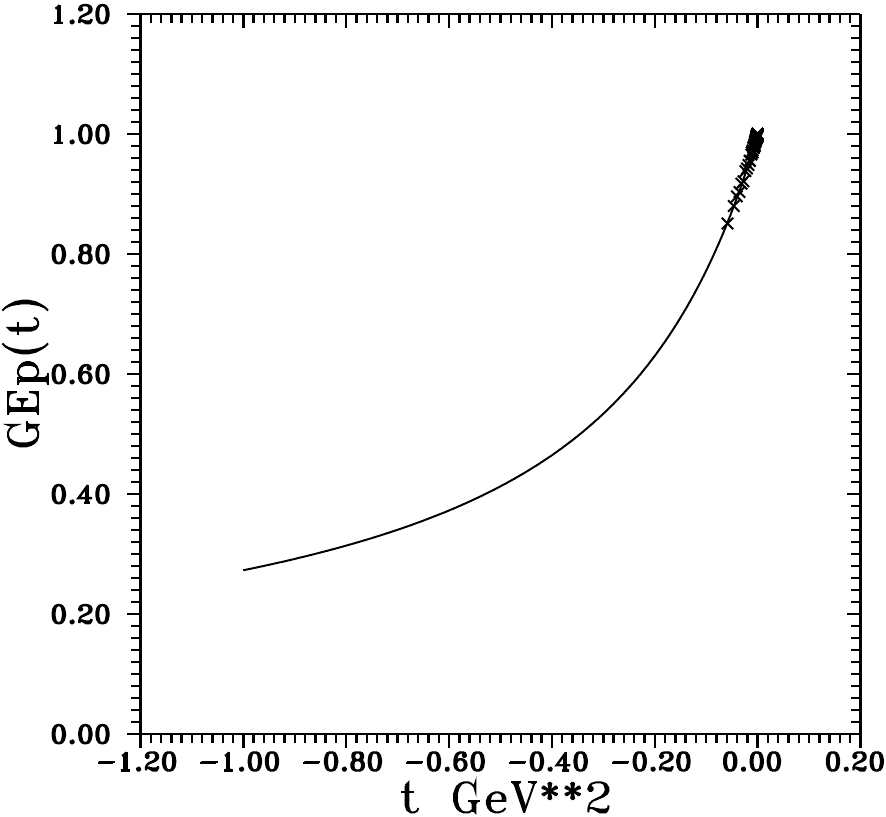}
\caption{A description of the PRad data on $G^p_E(t)$ by the most accomplished U$\&$A model of the proton EM structure in {\bf Appendix A}.}\label{Fig:3}
\end{figure}

  In the analysis of the PRad data the errors of $(f^{(2)}_{\phi' pp}/f_{\phi'})$, $(f^{(2)}_{\omega pp}/f_{\omega})$, and $(f^{(2)}_{\phi pp}/f_{\phi})$ parameters
noticeably exceed the central value, indicating their unimportant contribution to a description of the PRad data measured in very narrow interval of "t". Therefore in the subsequent analysis they have been fixed at the found optimal values from the first analysis.

Then the parameter values from TABLE II in $G^p_E(t)$ provide the proton charge (\textit{rms}) radius value
\begin{eqnarray}\label{PRadnov}
  r_p=0.8342 \pm 0.0072 fm,
\end{eqnarray}
to be consistent with the most credible value from the muon hydrogen atom Lamb shift measurements $r_p=0.84184\pm0.00067 fm$.

   Finally we present in Fig. 4 analytic continuations of the both fitted results of the MAMI and PRad data simultaneously into higher negative values of the momentum
transfer squared "t" up to -1.0 $GeV^2$, which demonstrate inconsistency between MAMI and PRad data more clearly. As the charge proton radius value from PRad data is supported by the credible value $r_p=0.84184\pm0.00067 fm$ from the muon hydrogen atom Lamb shift measurements, we conjecture that the PRad data on the proton electromagnetic for factor, though in very narrow interval of the momentum transfer squared, are more reliable in comparison with the MAMI data.

\begin{figure}[ht]
\includegraphics[width=80mm]{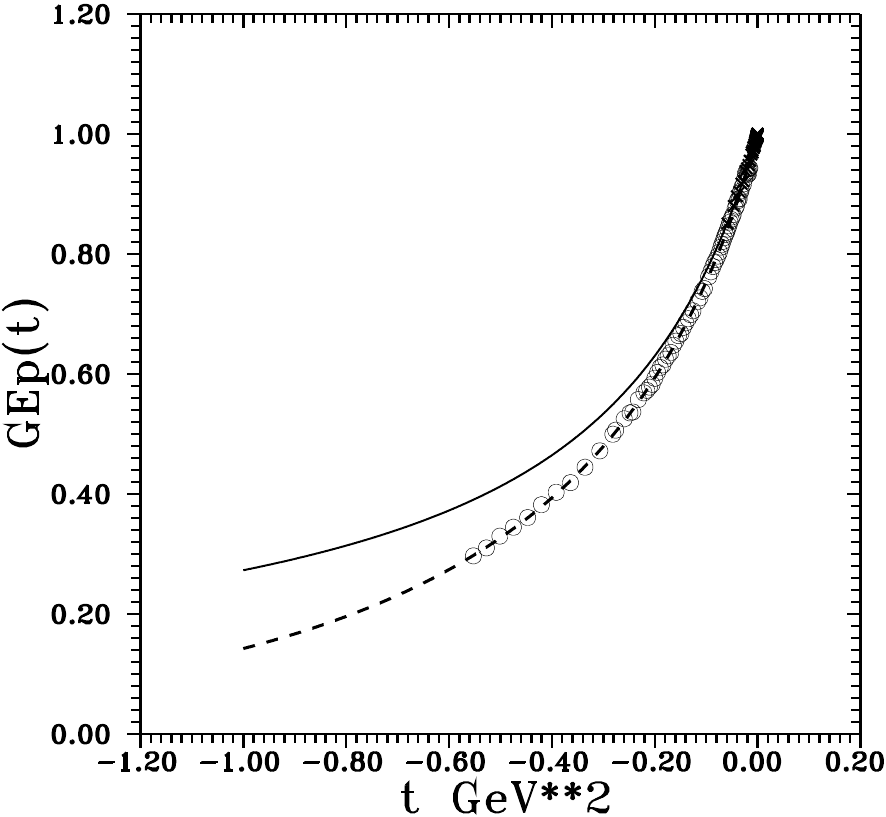}
\caption{A comparison of analytic continuations of a description of the MAMI and  PRad data on $G^p_E(t)$ in higher negative values of the momentum
transfer squared "t" by the most accomplished U$\&$A model of the proton EM structure in {\bf Appendix A}.}\label{Fig:4}
\end{figure}

   Nevertheless, our conclusions should be confirmed or disproved by a new experimental measurements.

\section{Conclusions}

   Two recent precise independent measurements of the $G_{Ep}(t)$ for the values of "t" very near to the origin in the spacelike region \cite{Bernauer} and
\cite{Xiong} have been analysed by the same form of the U$\&$A model with 12 free parameters, in order to demonstrate their differences, giving reasons for generation of two different values of the proton charge mean square radius values.

   As the resultant proton charge radius value from PRad data $r_p=0.83425 \pm 0.0072 fm$ is closer to the most credible value of the proton charge (\textit{rms})
radius $r_p=0.84184 \pm 0.00067 fm$, obtained by a reliable measurement of the muon hydrogen atom Lamb shifts, we are coming to a conclusion that the PRad data on the proton electromagnetic for factor, though measured in narrower interval of the momentum transfer squared, are more credible in comparison with the MAMI data.

\medskip

   The support of the Slovak Grant Agency for Sciences VEGA, grant No. 2/0084/25 is acknowledged.

   {\bf Appendix A}

  The most accomplished Unitary and Analytic model for the nucleon isoscalar and isovector Dirac and Pauli FFs.
\begin{eqnarray}\label{FN1s}\nonumber
  F_{1s}[V(s)]=\Bigg(\frac{1-V^2}{1-V^2_N}\Bigg)^4\Bigg\{\frac{1}{2}H_{\omega''}(V)H_{\phi''}(V)\\\nonumber
  +\Bigg[H_{\phi''}(V)H_{\omega'}(V)\frac{(C^{1s}_{\phi''}-C^{1s}_{\omega'})}{(C^{1s}_{\phi''}-C^{1s}_{\omega''})}+
  H_{\omega''}(V)H_{\omega'}(V)\frac{(C^{1s}_{\omega''}-C^{1s}_{\omega'})}{(C^{1s}_{\omega''}-C^{1s}_{\phi''})}\\
  -H_{\omega''}(V)H_{\phi''}(V)\Bigg](f^{(1)}_{\omega'NN}/f_{\omega'})\nonumber\\
  +\Bigg[H_{\phi''}(V)H_{\phi'}(V)\frac{(C^{1s}_{\phi''}-C^{1s}_{\phi'})}{(C^{1s}_{\phi''}-C^{1s}_{\omega''})}+
  H_{\omega''}(V)H_{\phi'}(V)\frac{(C^{1s}_{\omega''}-C^{1s}_{\phi'})}{(C^{1s}_{\omega''}-C^{1s}_{\phi''})}\nonumber\\
  -H_{\omega''}(V)H_{\phi''}(V)\Bigg](f^{(1)}_{\phi'NN}/f_{\phi'})\\\nonumber
  +\Bigg[H_{\phi''}(V)L_{\omega}(V)\frac{(C^{1s}_{\phi''}-C^{1s}_{\omega})}{(C^{1s}_{\phi''}-C^{1s}_{\omega''})}+
  H_{\omega''}(V)L_{\omega}(V)\frac{(C^{1s}_{\omega''}-C^{1s}_{\omega})}{(C^{1s}_{\omega''}-C^{1s}_{\phi''})}\\\nonumber
  -H_{\omega''}(V)H_{\phi''}(V)\Bigg](f^{(1)}_{\omega NN}/f_{\omega})\\\nonumber
  +\Bigg[H_{\phi''}(V)L_{\phi}(V)\frac{(C^{1s}_{\phi''}-C^{1s}_{\phi})}{(C^{1s}_{\phi''}-C^{1s}_{\omega''})}+
  H_{\omega''}(V)L_{\phi}(V)\frac{(C^{1s}_{\omega''}-C^{1s}_{\phi})}{(C^{1s}_{\omega''}-C^{1s}_{\phi''})}\\
  -H_{\omega''}(V)H_{\phi''}(V)\Bigg](f^{(1)}_{\phi NN}/f_{\phi})\Bigg\}\nonumber
\end{eqnarray}

with 5 free parameters
$(f^{(1)}_{\omega'NN}/f_{\omega'}), (f^{(1)}_{\phi'NN}/f_{\phi'}),
(f^{(1)}_{\omega NN}/f_{\omega}), (f^{(1)}_{\phi NN}/f_{\phi}),
s^{1s}_{in}$,

\begin{eqnarray}\label{FN1v}\nonumber
  F_{1v}[V(s)]=\Bigg(\frac{1-V^2}{1-V^2_N}\Bigg)^4\Bigg\{\frac{1}{2}L_\rho(V)L_{\rho'}(V)\\
  +\Bigg[L_{\rho'}(V)L_{\rho''}(V)\frac{(C^{1v}_{\rho'}-C^{1v}_{\rho''})}{(C^{1v}_{\rho'}-C^{1v}_\rho)}+
  L_\rho(V)L_{\rho''}(V)\frac{(C^{1v}_\rho-C^{1v}_{\rho''})}{(C^{1v}_\rho-C^{1v}_{\rho'})}\\\nonumber
  -L_\rho(V)L_{\rho'}(V)\Bigg](f^{(1)}_{\rho NN}/f_{\rho})\Bigg\}
\end{eqnarray}

with 2 free parameters
$(f^{(1)}_{\rho NN}/f_{\rho})$ and $s^{1v}_{in}$,

\begin{eqnarray}\label{FN2s}\nonumber
  F_{2s}[V(s)]=\Bigg(\frac{1-V^2}{1-V^2_N}\Bigg)^6\Bigg\{\frac{1}{2}(\mu_p+\mu_n-1)H_{\omega''}(V)H_{\phi''}(V)H_{\omega'}(V)\\\nonumber
  +\Bigg[H_{\phi''}(V)H_{\omega'}(V)H_{\phi'}(V)\frac{(C^{2s}_{\phi''}-C^{2s}_{\phi'})(C^{2s}_{\omega'}-C^{2s}_{\phi'})}
  {(C^{2s}_{\phi''}-C^{2s}_{\omega''})(C^{2s}_{\omega'}-C^{2s}_{\omega''})}\\\nonumber
  +H_{\omega''}(V)H_{\omega'}(V)H_{\phi'}(V)\frac{(C^{2s}_{\omega''}-C^{2s}_{\phi'})(C^{2s}_{\omega'}-C^{2s}_{\phi'})}
  {(C^{2s}_{\omega''}-C^{2s}_{\phi''})(C^{2s}_{\omega'}-C^{2s}_{\phi''})}\\\nonumber
  +H_{\omega''}(V)H_{\phi''}(V)H_{\phi'}(V)\frac{(C^{2s}_{\omega''}-C^{2s}_{\phi'})(C^{2s}_{\phi''}-C^{2s}_{\phi'})}
  {(C^{2s}_{\omega''}-C^{2s}_{\omega'})(C^{2s}_{\phi''}-C^{2s}_{\omega'})}\\\nonumber
  -H_{\omega''}(V)H_{\phi''}(V)H_{\omega'}(V)\Bigg](f^{(2)}_{\phi'NN}/f_{\phi'})\\\nonumber
  +\Bigg[H_{\phi''}(V)H_{\omega'}(V)L_{\omega}(V)\frac{(C^{2s}_{\phi''}-C^{2s}_{\omega})(C^{2s}_{\omega'}-C^{2s}_{\omega})}
  {(C^{2s}_{\phi''}-C^{2s}_{\omega''})(C^{2s}_{\omega'}-C^{2s}_{\omega''})}\\\nonumber
  +H_{\omega''}(V)H_{\omega'}(V)L_{\omega}(V)\frac{(C^{2s}_{\omega''}-C^{2s}_{\omega})(C^{2s}_{\omega'}-C^{2s}_{\omega})}
  {(C^{2s}_{\omega''}-C^{2s}_{\phi''})(C^{2s}_{\omega'}-C^{2s}_{\phi''})}+\\
  +H_{\omega''}(V)H_{\phi''}(V)L_{\omega}(V)\frac{(C^{2s}_{\omega''}-C^{2s}_{\omega})(C^{2s}_{\phi'}-C^{2s}_{\omega})}
  {(C^{2s}_{\omega''}-C^{2s}_{\omega'})(C^{2s}_{\phi''}-C^{2s}_{\omega'})}\\\nonumber
  -H_{\omega''}(V)H_{\phi''}(V)H_{\omega'}(V)\Bigg](f^{(2)}_{\omega NN}/f_{\omega})\\\nonumber
  +\Bigg[H_{\phi''}(U)H_{\omega'}(U)L_{\phi}(U)\frac{(C^{2s}_{\phi''}-C^{2s}_{\phi})(C^{2s}_{\omega'}-C^{2s}_{\phi})}
  {(C^{2s}_{\phi''}-C^{2s}_{\omega''})(C^{2s}_{\omega'}-C^{2s}_{\omega''})}\\\nonumber
  +H_{\omega''}(V)H_{\omega'}(V)L_{\phi}(V)\frac{(C^{2s}_{\omega''}-C^{2s}_{\phi})(C^{2s}_{\omega'}-C^{2s}_{\phi})}
  {(C^{2s}_{\omega''}-C^{2s}_{\phi''})(C^{2s}_{\omega'}-C^{2s}_{\phi''})}\\\nonumber
  +H_{\omega''}(V)H_{\phi''}(V)L_{\phi}(V)\frac{(C^{2s}_{\omega''}-C^{2s}_{\phi})(C^{2s}_{\phi''}-C^{2s}_{\phi})}
  {(C^{2s}_{\omega''}-C^{2s}_{\omega'})(C^{2s}_{\phi''}-C^{2s}_{\omega'})}\\\nonumber
  -H_{\omega''}(V)H_{\phi''}(V)H_{\omega'}(V)\Bigg](f^{(2)}_{\phi NN}/f_{\phi})\Bigg\}
\end{eqnarray}

with 4 free parameters
$(f^{(2)}_{\phi'NN}/f_{\phi'})$, $(f^{(2)}_{\omega NN}/f_{\omega})$,
$(f^{(2)}_{\phi NN}/f_{\phi}), s^{2s}_{in}$,

 and
\begin{eqnarray}\label{FN2v}
  F_{2v}[V(s)]=\Bigg(\frac{1-V^2}{1-V^2_N}\Bigg)^6\Bigg\{\frac{1}{2}(\mu_p-\mu_n-1)L_\rho(V)L_{\rho'}(V)H_{\rho''}(V)\Bigg\}
\end{eqnarray}
dependent on only 1 free parameter $s^{2v}_{in}$.

   The lower $L$ and the higher $H$ denotations have the following explicit forms
\begin{eqnarray}
  L_r(V)=\frac{(V_N-V_r)(V_N-V^*_r)(V_N-1/V_r)(V_N-1/V^*_r)}{(V-V_r)(V-V^*_r)(V-1/V_r)(V-1/V^*_r)},\\\label{eq19}
  C^{1s}_r=\frac{(V_N-V_r)(V_N-V^*_r)(V_N-1/V_r)(V_N-1/V^*_r)}{-(V_r-1/V_r)(V_r-1/V^*_r)}, r=\omega, \phi \nonumber
\end{eqnarray}
\begin{eqnarray}
  H_l(V)=\frac{(V_N-V_l)(V_N-V^*_l)(V_N+V_l)(V_N+V^*_l)}{(V-V_l)(V-V^*_l)(V+V_l)(V+V^*_l)},\\\label{eq20}
  C^{1s}_l=\frac{(V_N-V_l)(V_N-V^*_l)(V_N+V_l)(V_N+V^*_l)}{-(V_l-1/V_l)(V_l-1/V^*_l)}, l=
  \omega'', \phi'', \omega', \phi' \nonumber
\end{eqnarray}
\begin{eqnarray}
  L_k(V)=\frac{(V_N-V_k)(V_N-V^*_k)(V_N-1/V_k)(V_N-1/V^*_k)}{(V-V_k)(V-V^*_k)(V-1/V_k)(V-1/V^*_k)},\\ \label{eq21}
  C^{1v}_k=\frac{(V_N-V_k)(V_N-V^*_k)(V_N-1/V_k)(V_N-1/V^*_k)}{-(V_k-1/V_k)(V_k-1/V^*_k)}, k=\rho'',
  \rho', \rho \nonumber
\end{eqnarray}
\begin{eqnarray}
  L_r(V)=\frac{(V_N-V_r)(V_N-V^*_r)(V_N-1/V_r)(V_N-1/V^*_r)}{(V-V_r)(V-V^*_r)(V-1/V_r)(V-1/V^*_r)},\\ \label{eq22}
  C^{2s}_r=\frac{(V_N-V_r)(V_N-V^*_r)(V_N-1/V_r)(V_N-1/V^*_r)}{-(V_r-1/V_r)(V_r-1/V^*_r)}, r=\omega, \phi \nonumber
\end{eqnarray}
\begin{eqnarray}
  H_l(V)=\frac{(V_N-V_l)(V_N-V^*_l)(V_N+V_l)(V_N+V^*_l)}{(V-V_l)(V-V^*_l)(V+V_l)(V+V^*_l)},\\ \label{eq23}
  C^{2s}_l=\frac{(V_N-V_l)(V_N-V^*_l)(V_N+V_l)(V_N+V^*_l)}{-(V_l-1/V_l)(V_l-1/V^*_l)}, l=
  \omega'', \phi'', \omega', \phi' \nonumber
\end{eqnarray}
\begin{eqnarray}
  L_k(V)=\frac{(V_N-V_k)(V_N-V^*_k)(V_N-1/V_k)(V_N-1/V^*_k)}{(V-V_k)(V-V^*_k)(V-1/V_k)(V-1/V^*_k)},\\\label{eq24}
  C^{2v}_k=\frac{(V_N-V_k)(V_N-V^*_k)(V_N-1/V_k)(V_N-1/V^*_k)}{-(V_k-1/V_k)(V_k-1/V^*_k)}, k=\rho', \rho \nonumber
\end{eqnarray}
\begin{eqnarray}
  H_{\rho''}(V)=\frac{(V_N-V_{\rho''})(V_N-V^*_{\rho''})(V_N+V_{\rho''})(V_N+V^*_{\rho''})}
  {(V-V_{\rho''})(V-V^*_{\rho''})(V+V_{\rho''})(V+V^*_{\rho''})},\\ \label{eq25}
  C^{2v}_{\rho''}=\frac{(V_N-V_{\rho''})(V_N-V^*_{\rho''})(V_N+V_{\rho''})(V_N+V^*_{\rho''})}{-(V_{\rho''}-1/V_{\rho''})(V_{\rho''}-1/V^*_{\rho''})}.\nonumber
\end{eqnarray}

\end{document}